\documentclass[12pt]{elsarticle}
\usepackage[margin=2.5cm]{geometry}
\usepackage{lipsum}
\usepackage{float}
\makeatletter
\def\ps@pprintTitle{%
   \let\@oddhead\@empty
   \let\@evenhead\@empty
   \def\@oddfoot{\reset@font\hfil\thepage\hfil}
   \let\@evenfoot\@oddfoot
}
\makeatother

\usepackage{amsfonts,color,morefloats,pslatex}
\usepackage{amssymb,amsthm, amsmath,latexsym}
\usepackage{longtable,amsmath,booktabs,array}
\allowdisplaybreaks[4]
\biboptions{numbers,sort&compress}
\newcolumntype{C}{>{\centering\arraybackslash}p{0.3\textwidth}}
\newcolumntype{D}{>{\raggedright\arraybackslash}p{0.4\textwidth}}

\newtheorem{theorem}{Theorem}
\newtheorem{lemma}[theorem]{Lemma}

\newtheorem{corollary}[theorem]{Corollary}

\newtheorem{remark}[theorem]{Remark}

\newcommand{\tr}{{\mathrm{Tr}}}
\newcommand{\Tr}{{\mathrm{Tr}}}
\newcommand{\Norm}{{\mathrm{N}}}
\newcommand{\gf}{{\mathrm {GF}}}

\newcommand{\wt}{{\mathtt{wt}}}

\newcommand{\C}{{\mathcal{C}}}

\newcommand{\bb}{{\mathbf{b}}}
\newcommand{\bc}{{\mathbf{c}}}

\newcommand{\bzero}{{\mathbf{0}}}

\usepackage{blindtext}
\begin{document}

\title{Construction of complex codebooks from linear codes}

\tnotetext[fn1]{
This research was supported by the National Natural Science
Foundation of China under Grant 12271059. 
}

\author[author1,author2]{Chenkun Xie}
\ead{13095999956@163.com}
\author[author1,author2]{Ziling Heng\corref{cor}}
\ead{zilingheng@chd.edu.cn}

\cortext[cor]{Corresponding author}
\address[author1]{School of Science, Chang'an University, Xi'an 710064, China}
\address[author2]{ State Key Laboratory of Integrated Services Networks, Xidian University, Xi’an 710071, China}

\begin{abstract}
Complex codebooks with low cross-correlation are essential in code division multiple access systems, as they enable effective differentiation of signals from different users and help minimize interference. Constructing codebooks with low cross-correlation has been a compelling research topic for decades. The objective of this paper is to construct complex codebooks from $p$-ary linear codes over finite fields, for which the complete weight distributions of the linear codes are key to determining the maximum cross-correlation magnitude of the codebooks. This reveals a fundamental connection between the complete weight distribution of a linear code and the maximum cross-correlation magnitude of the corresponding codebook.
The construction proposed in this paper produces some known codebooks as well as new ones. As a byproduct, we derive some new bounds on the minimum distances of linear codes, which are tighter than the Griesmer bound under certain conditions.
\end{abstract}


\maketitle

%

\section{Introduction}
In code division multiple access (CDMA) systems, there exists a critical need for codebooks (also referred to as signal sets) featuring low cross-correlation, since they facilitate effective separation of signals transmitted by distinct users and contribute to interference mitigation. An $(N,K)$ codebook $\mathcal{B}$ is defined as a set $\{\textbf{b}_{0},\textbf{b}_{1},..., \textbf{b}_{N-1}\}$, where each codeword $\textbf{b}_{l}$, $0 \leq l \leq N-1$, is a unit-norm $1 \times K$ complex vector over a given alphabet.
The alphabet size of a codebook is defined as the number of elements in the alphabet. The alphabet size of a codebook is required to be small for implementation reasons.
 The maximum cross-correlation magnitude of an $(N,K)$ codebook $\mathcal{B}$ is defined by
\begin{eqnarray*}
I_{\max}(\mathcal{B})= \max\limits_{0 \leq i<j \leq N-1} \left| \textbf{b}_{i}\textbf{b}_{j}^{H} \right|,
\end{eqnarray*}
where $\textbf{b}^{H}$ denotes the conjugate transpose of a complex vector $\textbf{b}$.

For a given $K$, it is desirable to construct an $(N,K)$ codebook such that $N$ is as large as possible and $I_{\max}(\mathcal{B})$ is as small as possible simultaneously.
However, the Welch and Levenshtein bounds impose a trade-off among the parameters $N$, $K$, and $I_{\max}(\mathcal{B})$ of a codebook $\mathcal{B}$.

\begin{lemma}[Welch bound]\cite{W}\label{lem-wel}
For any $(N,K)$ codebook $\mathcal{B}$ with $N\geq K$, 
\begin{eqnarray}\label{eqn-I.1}
I_{\max}(\mathcal{B})\geq \sqrt{\frac{N-K}{(N-1)K}}.
\end{eqnarray}
In addition, the equality in (\ref{eqn-I.1}) is achieved if and only if
\begin{eqnarray*}|\textbf{b}_{i}\textbf{b}_{j}^{H}|=\sqrt{\frac{N-K}{(N-1)K}}
\end{eqnarray*}
for all pairs $(i,j)$ with $i\neq j$.
\end{lemma}

A codebook $\mathcal{B}$ that achieves the Welch bound in (\ref{eqn-I.1}) is called a maximum-Welch-bound-equality (MWBE) codebook \cite{XZG}, with the achieved bound denoted by $I_{W}$. MWBE codebooks have been applied in a variety of areas, e.g., CDMA communications \cite{MM}, space-time coding \cite{TK}, and compressed sensing \cite{TKK}.
 In \cite{TKK}, an MWBE codebook was studied as an equiangular tight frame. To the best of our knowledge, only a limited number of MWBE codebook constructions have been reported in the literature, namely the following.
\begin{enumerate}
\item In \cite{S,XZG}, optimal $(N,N)$ and $(N,N-1)$ codebooks for $N>1$ were obtained from (inverse) discrete Fourier transform matrices as well as from ideal two-level autocorrelation sequences.
\item In \cite{CHS,SH}, optimal $(N,K)$ codebooks derived from conference matrices were presented for the cases where $N = 2K = 2^{d+1}$ (with $d$ a positive integer) and $N = 2K = p^{d} + 1$ (with $p$ a prime and $d$ a positive integer).
\item In \cite{D,DF2,XZG}, optimal $(N,K)$ codebooks were constructed using cyclic difference sets in the Abelian group $(\mathbb{Z}_N, +)$, in the additive groups of finite fields, and in general Abelian groups.
\item In \cite{FMT}, optimal $(N,K)$ codebooks were constructed using $(2,k,v)$-Steiner systems.
\end{enumerate}

The Welch bound on $I_{\max}(\mathcal{B})$ is not tight when $N > K(K+1)/2$ for real codebooks and when $N > K^2$ for general (or complex) codebooks. The following Levenshtein bound turns out to be tighter than the Welch bound.
\begin{lemma}[Levenshtein bound]\cite{Le}\label{lem-lev}
For any real-valued codebook $\mathcal{B}$ with $N>K(K+1)/2$,
\begin{eqnarray}\label{eqn-I.2}
I_{\max}(\mathcal{B})\geq \sqrt{\frac{3N-K^{2}-2K}{(N-K)(K+2)}}.
\end{eqnarray}
For any complex-valued codebook $\mathcal{B}$ with $N>K^{2}$,
\begin{eqnarray}\label{eqn-I.3}
I_{\max}(\mathcal{B})\geq \sqrt{\frac{2N-K^{2}-K}{(N-K)(K+1)}}.
\end{eqnarray}
\end{lemma}

In general, it is very challenging to construct codebooks that achieve the Levenshtein bound, denoted by $I_L$ (the right-hand side of (\ref{eqn-I.2}) or (\ref{eqn-I.3})). Only a few constructions of such codebooks are known. These codebooks meeting the Levenshtein bound have been constructed from Kerdock codes \cite{CCKS, XDM}, perfect nonlinear functions \cite{DY}, bent functions over finite fields \cite{ZDL}, and bent functions over Galois rings \cite{HY}. Codebooks achieving the Levenshtein bound find applications in quantum physics, as well as in the design of spreading sequences for CDMA and sets of mutually unbiased bases \cite{DY, WF}.

Because constructing optimal codebooks is highly challenging and known optimal codebooks have severely restricted parameters, significant research has focused on codebooks that asymptotically approach the Welch bound or the Levenshtein bound (e.g., \cite{HDY,HW,Luo,TZZ,ZF1}).
For such codebooks, the maximum cross-correlation magnitude $I_{\max}(\mathcal{B})$ is slightly larger than either the Welch bound $I_{W}$ or the Levenshtein bound $I_{L}$, while being capable of asymptotically approaching one of them, meaning that
$$
\lim_{N \rightarrow \infty}\frac{I_{\max}}{I_W}=1\mbox{ or }\lim_{N \rightarrow \infty}\frac{I_{\max}}{I_L}=1.
$$
Such codebooks are referred to as asymptotically optimal.
Based on the theory of codes and signal sets, Sarwate constructed a family of asymptotically optimal codebooks \cite{S}. Subsequently, researchers have employed almost difference sets or relative difference sets to construct several families of asymptotically optimal codebooks \cite{D,DF,LYH,ZF1,ZT}. Starting from binary sequences, Yu proposed another class of asymptotically optimal codebooks \cite{Y}. Heng and Chen constructed multiple classes of asymptotically optimal codebooks from certain hybrid character sums \cite{HC}. Very recently, Heng and Wang utilized hybrid character sums from vectorial dual-bent functions to construct three classes of asymptotically optimal complex codebooks \cite{HZW}.

Constructing codebooks with low cross-correlation has been a compelling research topic for decades. In 2015, Xiang, Ding, and Mesnager proposed a generic construction of codebooks based on binary codes and presented a new class of codebooks that asymptotically meet the Levenshtein bound \cite{XDM}. Motivated by their work, we extend this construction from one based on binary codes to one based on general $p$-ary linear codes. We show that the complete weight distributions of the linear codes play a key role in determining the maximum cross-correlation magnitude of the codebooks, revealing a fundamental connection between the complete weight distribution and the maximum cross-correlation magnitude. The proposed construction yields some known codebooks as well as new ones. As a byproduct, we derive several new bounds on the minimum distances of linear codes, which are tighter than the Griesmer bound under certain conditions.

\section{Preliminaries}
In this section, we recall some basic concepts on characters of finite fields, Gauss periods and linear codes over finite fields.
\subsection{Characters of finite fields and Gauss periods}
Throughout this paper, let $q=p^m$ for a prime $p$ and a positive integer $m$, $\gf(q)$ be the finite field with $q$ elements, $\alpha$ be a primitive element of $\gf(q)$, $\tr_{q/p}$ be the trace function from $\gf(q)$ to $\gf(p)$ defined by $\tr_{q/p}(x)=\sum_{j=0}^{m-1}x^{p^j}$ for $x\in \gf(q)$, and $\zeta_u$ be the primitive $u$-th root of complex unity for a positive integer $u$.

 For any $a\in \gf(q)$, an \emph{additive character} of $\gf(q)$ is defined by
$$\chi_{a}(x)=\zeta_{p}^{\tr_{q/p}(ax)},\ x\in \gf(q).$$
The set $\{\chi_a : a \in \gf(q)\}$ contains all the additive characters of $\gf(q)$ and is clearly isomorphic to $\gf(q)$. In particular, $\chi_0$ is called the \emph{trivial additive character}, and $\chi_1$ is called the \emph{canonical additive character} of $\gf(q)$.
For $j=0,1,\ldots,q-2$, an \emph{multiplicative character} of $\gf(q)$ is defined by 
$$\psi_j(\alpha^k)=\zeta_{q-1}^{jk},\ k=0,1,\ldots,q-2.$$
The set $\{\psi_j : j=0,1,\ldots,q-2\}$ contains all the multiplicative characters of $\gf(q)$ and is clearly isomorphic to $\gf(q)^*$.
In particular, if $q$ is odd, $\tilde{\eta}:=\psi_{(q-1)/2}$ is referred to as the quadratic character of  $\gf(q)$.

Let $q-1=nM$ for integers $n>1,M>1$. The \emph{cyclotomic classes} of order $M$ of  $\gf(q)$ are defined by
$$C_i^{(M,q)}=\alpha^{i}\langle\alpha^M\rangle\mbox{ for }i=0,1,\ldots,M-1,$$
where $\langle\alpha^M\rangle$ is a subgroup of $\gf(q)^*$ generated by $\alpha^M$. The \emph{Gauss periods} are defined by
$$\eta_{i}^{(M,q)}=\sum_{x\in C_i^{(M,q)}}\chi(x),\ i=0,1,\ldots,M-1,$$ where $\chi$ is the canonical additive character of $\gf(q)$. If $M=2$, the \emph{Gauss periods} are given as follows.
\begin{lemma}\label{lem-Gaussperiod}\cite[Lemma 11]{DY1}
If $M=2$ and $q=p^{m}$, then
\begin{eqnarray*}
\eta_{0}^{(2,q)}=
\left\{
\begin{array}{ll}
\frac{-1+(-1)^{m-1}\sqrt{q}}{2} & \mbox{ if } p\equiv 1\pmod{4},\\
\frac{-1+(-1)^{m-1}(\sqrt{-1})^{m}\sqrt{q}}{2} & \mbox{ if } p\equiv 3\pmod{4},
\end{array}
\right.
\end{eqnarray*}
and $\eta_{1}^{(2,q)}=-1-\eta_{0}^{(2,q)}$.
\end{lemma}

The following character sum is crucial for our main results.
\begin{lemma}\cite{LN}\label{eta(x)}
Let $f(x)=a_2x^2+a_1x+a_0\in \gf(q)[x]$ with $q$ odd and $a_2\ne 0$. Set $\Delta=a_1^2-4a_0a_2$. Let $\tilde{\eta}$ be the quadratic character of $\gf(q)$. Then
\begin{eqnarray*}
\sum_{c\in\gf(q)}\tilde{\eta}(f(c))=
\left\{
\begin{array}{ll}
-\eta(a_2) & \mbox{ if } \Delta \ne 0,\\
(q-1)\eta(a_2) & \mbox { if } \Delta = 0.
\end{array}
\right.
\end{eqnarray*}
\end{lemma}

\subsection{Linear codes over finite fields}
Linear codes over finite fields form a very important class of error-correcting codes, with applications in authentication codes, association schemes, secret sharing schemes, and so on.Let $p$ be a prime and $k$ a positive integer. 
An $[n,k,d]$ linear code $\mathcal{C}$ over $\gf(p)$ is a $k$-dimensional subspace of $\gf(p)^{n}$ with minimum Hamming distance $d$, where $\gf(p)$ denotes the finite field with $p$ elements. The number of codewords in $\mathcal{C}$ of Hamming weight $i$ is denoted by $A_i$. The weight enumerator of $\mathcal{C}$ is defined as
$$1+A_1z+A_2z^{2}+\cdots+A_nz^{n}.$$
The sequence $(1, A_1, \dots, A_n)$ is called the weight distribution of $\mathcal{C}$. There exists a tradeoff among the parameters of a linear code. The well-known Griesmer bound is given as follows. 
\begin{lemma}\cite{GM}\label{GMbound}
Let $\mathcal{C}$ be a $p$-ary linear code with parameters $[n,k,d]$. Then
$$
n\geq \sum_{i=0}^{k-1}\left\lceil\frac{d}{p^i}\right\rceil.
$$
\end{lemma}

Let $\mathcal{C}$ be an $[n,k]$ linear code over $\gf(p)$. For any codeword $\bc=\{c_0,c_1,\ldots,c_{n-1}\}\in \C$, let $$N_{j}(\bc):=\sharp\{c_i=j:0\leq i \leq n-1\}$$
for $j=0,1,\ldots,p-1$. The distribution of the $p$-tuples in the following multiset
$$\left\{\left(N_{0}(\bc),N_{1}(\bc),\ldots,N_{p-1}(\bc)\right):\bc\in \C\right\}$$ is called the \emph{complete weight distribution} of $\C$. The polynomial
$$W_{\C}(x_0,x_1,\ldots,x_{p-1})=\sum_{\bc\in \C}\prod _{j=0}^{p-1}x_{j}^{N_{j}(\bc)}$$ is called the \emph{complete weight enumerator} of $\C$.
The complete weight distribution of a code counts the codewords by the multiplicity of each symbol appearing in each codeword. In particular, for $p=2$, the complete weight distribution reduces to the ordinary weight distribution. In general, however, determining the complete weight distribution is considerably more difficult than determining the weight distribution of a code. To date, the complete weight distributions have been determined for only a handful of linear codes (e.g. \cite{BAE, BM, LYF, ZXF}).

\subsubsection{Complete weight enumerators of some irreducible cyclic codes}
For a finite filed $\gf(p)$, let $m$ be the order of $p$ modulo $n$. Let $\gf(q)$ be a finite field with $q=p^{m}$ elements and $\gf(q)^{*}=\langle\alpha\rangle$.  Denote $q-1=nM$ with integers $n,M\geq1$. Then a class of irreducible cyclic codes is defined as
\begin{eqnarray}\label{defn-irrecode}
\C=\left\{\bc(a)=\left(\tr_{q/p}(a),\tr_{q/p}(a\alpha^M),\tr_{q/p}(a\alpha^{2M}),\ldots,\tr_{q/p}(a\alpha^{M(n-1)})\right):a\in \gf(q)\right\}.
\end{eqnarray}

For $M=2$, the complete weight enumerators of the cyclic code defined by Equation (\ref{defn-irrecode}) are given separately for even $m$ and odd $m$ as follows.

\begin{lemma}\label{lem-irrecode-even}\cite[Theorem 7]{BM}
Let $q=p^{m}$. If $M=2$, $m$ is even and $p$ is an odd prime, then the complete weight enumerator of the irreducible cyclic code in Equation (\ref{defn-irrecode}) is given by
$$W_{\C}(x_0,x_1,\ldots,x_{p-1})=x_{0}^{\frac{q-1}{2}}+\frac{q-1}{2}x_{0}^{A_0}(x_1x_2\cdots x_{p-1})^{A_1}+\frac{q-1}{2}x_{0}^{B_0}(x_1x_2\cdots x_{p-1})^{B_1},$$ where
\begin{eqnarray*}
A_0=\frac{q-p}{2p}-\frac{p-1}{2p}\sqrt{q},\ A_1=\frac{q}{2p}+\frac{1}{2p}\sqrt{q},\\
B_0=\frac{q-p}{2p}+\frac{p-1}{2p}\sqrt{q},\ B_1=\frac{q}{2p}-\frac{1}{2p}\sqrt{q}.
\end{eqnarray*}
\end{lemma}

\begin{lemma}\label{lem-irrecode-odd}\cite[Theorem 7]{BM}
Let $q=p^{m}$. If $M=2$, $m$ is odd and $p$ is an odd prime, then the complete weight enumerator of the irreducible cyclic code in Equation (\ref{defn-irrecode}) is given by
\begin{eqnarray*}W_{\C}(x_0,x_1,\ldots,x_{p-1})&=&x_{0}^{\frac{q-1}{2}}+\frac{q-1}{2}x_{0}^{A_0}\left(\prod_{a\in C_{0}^{(2,p)}}x_a\right)^{A_1}\left(\prod_{b\in C_{1}^{(2,p)}}x_b\right)^{A_2}\\
& &+\frac{q-1}{2}x_{0}^{A_0}\left(\prod_{a\in C_{0}^{(2,p)}}x_a\right)^{A_2}\left(\prod_{b\in C_{1}^{(2,p)}}x_b\right)^{A_1}
,\end{eqnarray*} where
\begin{eqnarray*}
A_0=\frac{q-p}{2p},\ A_1=\frac{q+\sqrt{pq}}{2p},\ A_2=\frac{q-\sqrt{pq}}{2p}.
\end{eqnarray*}
\end{lemma}

\subsubsection{Complete weight enumerators of some linear codes}
Let $q=p^m$, where $p$ is an odd prime and $m$ is a positive integer. Let $D=\{d_0,d_1,\cdots,d_{n-1}\}$ be a subset of $\gf(q)$. Define a linear code
over $\gf(p)$ of length $n$ as follows:
\begin{align}
\C_D:=\left\{\left(\Tr_{q/p}(xd_0),\Tr_{q/p}(xd_1),\ldots,\Tr_{q/p}(xd_{n-1})\right):x\in\gf(q)\right\}\label{eq-I.4}.
\end{align}
$D$ is called the defining set of $\C_D$. This defining-set construction was used by Ding et al. in \cite{DL1,DL2} to obtain good codes.
\begin{lemma}\cite[Theorem 2]{ZD}\label{lem-linear-1}
Let $q=p^m$, where $p$ is an odd prime and $m$ is a positive integer. Let $f(x)$ be a quadratic form of rank $r$ from $\gf(p^m)$ to $\gf(p)$. Let $D=\{x\in\gf(p^m)^*:f(x)=0\}$. If $r$ is odd, then the complete weight enumerator of the code $\C_D$ defined by (\ref{eq-I.4}) is
\begin{align*}
x_0^{A_0}+N_1x_0^{B_0}\prod_{i\in\gf(p)^*}x_i^{B_1}+N_2x_0^{C_0}\prod_{i\in\gf(p)^*}x_i^{C_1}+N_3x_0^{D_0}\prod_{i\in\gf(p)^*}x_i^{D_1},
\end{align*}
where
\begin{align*}
A_0&=p^{m-1}-1, \ &B_0&=p^{m-2}-1,\\
B_1&=p^{m-2}, \ &C_0&=p^{m-2}+(p-1)p^{m-\frac{r+3}{2}}-1,\\
C_1&=p^{m-2}-p^{m-\frac{r+3}{2}}, \ &D_0&=p^{m-2}-(p-1)p^{m-\frac{r+3}{2}}-1,\\
D_1&=p^{m-2}+p^{m-\frac{r+3}{2}}, \ &N_1&=p^m-p^r+p^{r-1}-1,\\
N_2&=\frac{p-1}{2}\left(p^{r-1}+p^{\frac{r-1}{2}}\right), \ &N_3&=\frac{p-1}{2}\left(p^{r-1}-p^{\frac{r-1}{2}}\right).
\end{align*}
\end{lemma}
\begin{lemma}\cite[Theorem 1]{LIW}\label{lem-linear-2}
Let $q=p^m$, where $p$ is an odd prime and $m$ is a positive integer. Let 
$$\C_D=\left\{\left(\Tr_{q/p}(ad_1^2),\Tr_{q/p}(ad_2^2),\cdots,\Tr_{q/p}(ad_n^2)\right):a\in \gf(q)\right\},$$ where
    $D=\{x\in\gf(q):\Tr_{q/p}(x)=b\}=\{d_1,d_2,\cdots,d_n\}$. For $b\in \gf(q)^*$, if $m>1$ and $m$ is odd, then $\C_D$ is a $[p^{m-1},m]$ linear code over $\gf(p)$ and 
    its complete weight enumerator is
    \begin{align*}
    &x_0^{p^{m-1}}+(p^{m-1}-1)\prod_{c\in\gf(p)}x_c^{p^{m-2}}+\sum_{t\in\gf(p)^*}\left(\frac{q}{2p}+\frac{1}{2}p^{\frac{m-1}{2}}\right)x_t^{p^{m-2}+(p-1)p^{\frac{m-3}{2}}}\prod_{\substack{c\ne t\\c\in\gf(p)}}x_c^{p^{m-2}-p^{\frac{m-3}{2}}}\\
    &+\sum_{t\in\gf(p)^*}\left(\frac{q}{2p}-\frac{1}{2}p^{\frac{m-1}{2}}\right)x_t^{p^{m-2}-(p-1)p^{\frac{m-3}{2}}}\prod_{\substack{c\ne t\\c\in\gf(p)}}x_c^{p^{m-2}+p^{\frac{m-3}{2}}}.
    \end{align*}
\end{lemma}

\section{A generic construction of complex codebooks from linear codes}\label{construction}
In this section, we shall present a generic construction of complex codebooks from  $p$-ary linear codes.  Then, we establish a connection between the complete weight distribution of a linear code and the maximum cross-correlation magnitude of its corresponding codebook. As a byproduct, we also give some new bounds on parameters of linear codes. 

\subsection{Complex codebooks from linear codes}
Let $\C$ be an $[n,k]$ linear code over $\gf(p)$, with minimum and maximum Hamming weights denoted by $w_{\min}$ and $w_{\max}$, respectively.
 Let $\wt(\bc)$ denote the Hamming weight of a codeword $\bc\in \C$. 
 Define a codebook $\mathcal{B}(\C)$ by
\begin{eqnarray}\label{mycodebook-1}
\mathcal{B}(\C)=\left\{\frac{1}{\sqrt{n}}\zeta_{p}^{\bc}:\bc\in \C\right\},
\end{eqnarray}
where $\zeta_{p}^{\bc}=\left(\zeta_{p}^{c_0},\zeta_{p}^{c_1},\ldots,\zeta_{p}^{c_{n-1}}\right)$ for any codeword
$$\bc=(c_0,c_1,\ldots,c_{n-1})\in \C.$$
This construction is generic in the sense that any linear code over $\gf(p)$ gives rise to a complex codebook $\mathcal{B}(\C)$.
Note that $\mathcal{B}(\C)$ has a small alphabet size $p$. 
The parameters of the codebook $\mathcal{B}(\C)$ are determined as follows.

\begin{theorem}\label{th-key1}
Let $\C$ be an $[n,k]$ linear code over $\gf(p)$.
Then $\mathcal{B}(\C)$ defined in Equation (\ref{mycodebook-1}) is a $(p^{k},n)$ codebook with alphabet size $p$ and
\begin{eqnarray*}I_{\max}(\mathcal{B}(\C))=\max\left\{\frac{1}{n}\left|\sum_{t=0}^{p-1}N_t(\bc)\zeta_{p}^{t}\right|
:\bc\in \C\setminus\{\bzero\}\right\},
\end{eqnarray*}
where $\left\{\left(N_{0}(\bc),N_{1}(\bc),\ldots,N_{p-1}(\bc)\right):\bc\in \C\right\}$ is the complete weight distribution of $\C$, with $\bzero$ the zero codeword.
\end{theorem}

\begin{proof}
By Equation (\ref{mycodebook-1}), $\mathcal{B}(\C)$ is a codebook with $p^k$ codewords, each of length $n$.
For any pair of distinct $\bb_1,\bb_2\in \mathcal{B}(\C)$, we assume that
$$\bb_1=\frac{1}{\sqrt{n}}\zeta_{p}^{\bc_1}\mbox{ and }\bb_2=\frac{1}{\sqrt{n}}\zeta_{p}^{\bc_2}$$ where
$$\bc_i=(c_{i,0},c_{i,1},\ldots,c_{i,n-1})$$ for $i=1,2$.
We then derive
\begin{eqnarray*}
\bb_1\bb_2^{H}=\frac{1}{n}\sum_{j=0}^{n-1}\zeta_{p}^{c_{1,j}-c_{2,j}}.
\end{eqnarray*}
Since $\C$ is linear, we have
$$\bc:=\bc_1-\bc_2=(c_{1,0}-c_{2,0},c_{1,1}-c_{2,1},\ldots,c_{1,n-1}-c_{2,n-1})\in \C$$ and $\bc\neq \bzero$.
Let $N_t(\bc),t=0,1,\ldots,p-1$, be defined as before.
Therefore, we deduce that
\begin{eqnarray*}
|\bb_1\bb_2^{H}|=\frac{1}{n}\left|\sum_{t=0}^{p-1}N_t(\bc)\zeta_{p}^{t}\right|.
\end{eqnarray*}
Then the proof is completed by noting that $\bc$ ranges over all nonzero codewords in $\C$ as $\bc_1$ and $\bc_2$ range over all codewords in $\C$, where $\bc_1\neq \bc_2$.
\end{proof}

As a special case, we immediately obtain the following corollary.

\begin{corollary}\label{cor-special1}
Let notation be as in Theorem \ref{th-key1}. Assume that $N_1(\bc)=N_2(\bc)=\cdots=N_{p-1}(\bc)$ for any $\bc \in  \C\setminus\{\bzero\}$. Then $\mathcal{B}(\C)$ defined in Equation (\ref{mycodebook-1}) is a $(p^{k},n)$ codebook with alphabet size $p$ and
\begin{eqnarray*}I_{\max}(\mathcal{B}(\C))&=&\max\left\{\frac{1}{n}\left|N_0(\bc)-N_1(\bc)\right|
:\bc\in \C\setminus\{\bzero\}\right\}\\
&=&\frac{\max\left\{(p-1)n-pw_{\min}, pw_{\max}-(p-1)n\right\}}{n(p-1)}.
\end{eqnarray*}
\end{corollary}
\begin{proof}
Since $\zeta+\zeta^2+\cdots+\zeta^{p-1}=-1$, by Theorem \ref{th-key1} we have
\begin{eqnarray*}
I_{\max}(\mathcal{B}(\C))&=&\max\left\{\frac{1}{n}\left|N_0(\bc)-N_1(\bc)\right|
:\bc\in \C\setminus\{\bzero\}\right\}\\
&=&\frac{1}{n}\max\left\{\left|(n-\wt(\bc))-\frac{\wt(\bc)}{p-1}\right|
:\bc\in \C\setminus\{\bzero\}\right\}\\
&=&\frac{1}{n}\max\left\{\left|(n-\frac{p\wt(\bc)}{p-1}\right|
:\bc\in \C\setminus\{\bzero\}\right\}\\
&=&\frac{\max\left\{\left|(p-1)n-pw_{\min}\right|,\left|(p-1)n-pw_{\max}\right|\right\}}{n(p-1)}\\
&=&\frac{\max\left\{(p-1)n-pw_{\min}, pw_{\max}-(p-1)n\right\}}{n(p-1)},
\end{eqnarray*}
where the last equality holds due to $w_{\max}\geq w_{\min}$.
This completes the proof.
\end{proof}

In what follows, we present an illustrative remark demonstrating that a multitude of linear codes satisfy the conditions of Corollary \ref{cor-special1}, which in turn enables the construction of known codebook families through a novel framework.

\begin{remark}
Some well-known codebooks can also be derived from Corollary \ref{cor-special1}, thereby providing a new approach.
\begin{enumerate}
\item[$\bullet$] Let $$\C=\left\{\left(\tr_{p^m/p}(ax)\right)_{x\in \gf(p^m)^{*}}:a\in \gf(p^m)\right\}.$$ Then it is easy to deduce $N_1(\bc)=N_2(\bc)=\cdots=N_{p-1}(\bc)=p^{m-1}$ and $N_0(\bc)=p^{m-1}-1$ for all $\bc\in \C\setminus\{\bzero\}$. By Corollary \ref{cor-special1}, we deduce that $\mathcal{B}(\C)$ is a $(p^m,p^m-1)$ optimal codebook achieving the Welch bound in (\ref{eqn-I.1}). This is a known codebook reported in \cite{XZG}.
\item[$\bullet$] Let $\C$ be the irreducible cyclic code in Lemma \ref{lem-irrecode-even}. Then this code satisfies the condition of Corollary \ref{cor-special1} and it is easy to deduce $$I_{\max}(\mathcal{B}(\C))=\frac{1}{\sqrt{p^m}-1}.$$
    Then $\mathcal{B}(\C)$  has parameters $(p^{m},\frac{p^m-1}{2})$ and
    is asymptotically optimal according to the Welch bound. This is a known codebooks reported in \cite[Theorem 8]{D} based on an almost difference set.
\end{enumerate}
\end{remark}
There also exist many other linear codes having the property in Corollary \ref{cor-special1}. For instance, the reader is referred to \cite{LYF}.

Now we use the linear code in Lemma \ref{lem-linear-1} to construct a new family of complex codebooks, which generalizes the family in \cite{Luo2}.

\begin{theorem} \label{codebook1}
Let $\C_D$ be the linear code in Lemma \ref{lem-linear-1} constructed from $f(x)$, where $f(x)$ is a quadratic form of rank $r$ from $\gf(p^m)$ to $\gf(p)$ for odd $r$. Then the codebook $\mathcal{B}(\C_D)$ defined in Equation (\ref{mycodebook-1}) has parameters $(p^m,p^{m-1}-1)$ with 
$$I_{\max}(\mathcal{B}(\C_D))=\frac{p^{m-\frac{r+1}{2}}+1}{p^{m-1}-1}.$$
In particular, $\mathcal{B}(\C_D)$ is asymptotically optimal with respect to the Welch bound if $r=m$. 
\end{theorem}

\begin{proof}
Note that the code $\C_D$ in Lemma \ref{lem-linear-1} satisfies the condition of Corollary \ref{cor-special1}. Then the desired conclusion follows from Lemma \ref{lem-linear-1} and Corollary \ref{cor-special1}. By Lemma \ref{lem-wel}, we can directly verify that $\mathcal{B}(\C_D)$ is asymptotically optimal with respect to the Welch bound if $r=m$.
\end{proof}

In fact, the condition in Corollary \ref{cor-special1} can be somewhat relaxed as follows.

\begin{corollary}\label{cor-special1.1}
Let notation be as in Theorem \ref{th-key1}. 
Assume that at least $p-1$ of the $N_i(\bc)$, $0\leq i\leq p-1$, are equal for every $\bc\in \C\setminus\{0\}$. 
Let $S$ be the collection of codewords $\bc \in \mathcal{C} \setminus \{0\}$ such that, for some $j$ (depending on $\bc$), the values $N_i(\bc)$ are equal for all $i\neq j$.
Then  $\mathcal{B}(\C)$ defined in Equation (\ref{mycodebook-1}) is a $(p^k,n)$ codebook with alphabet size $p$ and
$$I_{\max}(\mathcal{B}(\C))=\max\left\{\frac{1}{n}\left|N_j(\bc)-N_i(\bc)\right|
:\bc\in S\right\}.$$
\end{corollary}

\begin{proof}
By Theorem \ref{th-key1}, we have
\begin{eqnarray*}I_{\max}(\mathcal{B}(\C))=\max\left\{\frac{1}{n}\left|\sum_{t=0}^{p-1}N_t(\bc)\zeta_{p}^{t}\right|
:\bc\in \C\setminus\{\bzero\}\right\}.
\end{eqnarray*}
If all of the $N_i(\bc)$, $0\leq i\leq p-1$, are equal for some $\bc\in \C\setminus\{0\}$, then 
$$\sum_{t=0}^{p-1}N_t(\bc)\zeta_{p}^{t}=0.$$
For codewords $\bc \in \mathcal{C} \setminus \{0\}$ such that, for some $j$ (depending on $\bc$), the values $N_i(\bc)$ are equal for all $i\neq j$, we have
$$\sum_{t=0}^{p-1}N_t(\bc)\zeta_{p}^{t}=N_i(\bc)\sum_{t=0}^{p-1}\zeta_{p}^{t}+(N_j(\bc)-N_i(\bc))\zeta_{p}^{j}=(N_j(\bc)-N_i(\bc))\zeta_{p}^{j}.$$
Then the desired conclusion follows. 
\end{proof}

Note that the linear code in Lemma \ref{lem-linear-2} satisfies the condition of Corollary \ref{cor-special1.1}.
By Corollary \ref{cor-special1.1} and Lemma \ref{lem-linear-2}, we then derive another family of complex codebooks. 

\begin{theorem}\label{codebook2}
Let $\C_D$ be the linear code in Lemma \ref{lem-linear-2} for odd $m$. Then $\mathcal{B}(\C_D)$ is an asymptotically optimal $(p^m,p^{m-1})$ codebook with respect to the Welch bound,
with alphabet size $p$ and  $I_{\max}(\mathcal{B}(\C_D))=p^{-\frac{m-1}{2}}$. 
\end{theorem}

\begin{proof}
By Corollary \ref{cor-special1.1}, we directly have $I_{\max}(\mathcal{B}(\C_D))=p^{-\frac{m-1}{2}}$. 
Note that $I_W={\sqrt{\frac{p-1}{p^m-1}}}$. Then 
    $$
        \lim_{p \rightarrow \infty}\frac{I_{\max}}{I_W}=\sqrt{\frac{p^m-1}{p^m-p^{m-1}}}=1.
    $$
The desired conclusion follows. 
\end{proof}

The following corollary is another special case of Theorem \ref{th-key1}.

\begin{corollary}\label{cor-special2}
Let notation be as in Theorem \ref{th-key1}. 
Assume that $p$ is an odd prime, the set of all squares in $\gf(p)^*$ is denoted by $C_{0}^{(2,p)}=\{a_1,a_2,\cdots,a_{\frac{p-1}{2}}\}$ and the set of all nonsquares in $\gf(p)^*$ is denoted by $C_{1}^{(2,p)}=\{b_1,b_2,\cdots,b_{\frac{p-1}{2}}\}$. We also assume that
$$N_{a_1}(\bc)=N_{a_2}(\bc)=\cdots=N_{a_{\frac{p-1}{2}}}(\bc)$$ and
$$N_{b_1}(\bc)=N_{b_2}(\bc)=\cdots=N_{b_{\frac{p-1}{2}}}(\bc)$$ for any $\bc \in  \C\setminus\{\bzero\}$. Then  $\mathcal{B}(\C)$ defined in Equation (\ref{mycodebook-1})  is a $(p^{k},n)$ codebook with
\begin{eqnarray*}
& &I_{\max}(\mathcal{B}(\C))=\\
& &\left\{
\begin{array}{ll}
\max\left\{\frac{1}{n}\left|N_0+\frac{N_{a_1}(\bc)(\sqrt{p}-1)}{2}-\frac{N_{b_1}(\bc)(\sqrt{p}+1)}{2}\right|:\bc\in \C\setminus\{\bzero\}\right\} & \mbox{ if } p\equiv 1\pmod{4},\\
\max\left\{\frac{1}{n}\left|N_0+\frac{N_{a_1}(\bc)(\sqrt{-p}-1)}{2}-\frac{N_{b_1}(\bc)(\sqrt{-p}+1)}{2}\right|:\bc\in \C\setminus\{\bzero\}\right\} & \mbox{ if } p\equiv 3\pmod{4}.
\end{array}
\right.
\end{eqnarray*}
\end{corollary}
\begin{proof}
By the assumptions and Lemma \ref{lem-Gaussperiod}, we have
\begin{eqnarray*}
& &\frac{1}{n}\left|\sum_{t=0}^{p-1}N_t(\bc)\zeta_{p}^{t}\right|\\
&=&\frac{1}{n}\left|N_0+N_{a_1}(\bc)\sum_{x\in C_{0}^{(2,p)}}\zeta_{p}^{x}+N_{b_1}(\bc)\sum_{x\in C_{1}^{(2,p)}}\zeta_{p}^{x}\right|\\
&=&\frac{1}{n}\left|N_0+N_{a_1}(\bc)\eta_{0}^{(2,p)}+N_{b_1}(\bc)\eta_{1}^{(2,p)}\right|\\
&=&\left\{
\begin{array}{ll}
\frac{1}{n}\left|N_0+\frac{N_{a_1}(\bc)(\sqrt{p}-1)}{2}-\frac{N_{b_1}(\bc)(\sqrt{p}+1)}{2}\right| & \mbox{ if } p\equiv 1\pmod{4},\\
\frac{1}{n}\left|N_0+\frac{N_{a_1}(\bc)(\sqrt{-p}-1)}{2}-\frac{N_{b_1}(\bc)(\sqrt{-p}+1)}{2}\right| & \mbox{ if } p\equiv 3\pmod{4}.
\end{array}
\right.
\end{eqnarray*}
Then the desired conclusion follows from Theorem \ref{th-key1}.
\end{proof}

We remark that there also exist many linear codes whose complete weight distributions satisfying the condition of Corollary $\ref{cor-special2}$. For instance, the reader is referred to \cite{BM} and \cite{LYF} to find such codes. 
\begin{remark}
Some known codebooks produced by Corollary $\ref{cor-special2}$ are listed below. We provide a new approach to obtain them.
\begin{enumerate}
\item[$\bullet$] Choose the irreducible cyclic code $\C$ in Lemma \ref{lem-irrecode-odd} with $m$ odd and $p\equiv 1\pmod{4}$. Combining Lemma \ref{lem-irrecode-odd} and Corollary $\ref{cor-special2}$ yields
    $$I_{\max}(\mathcal{B}(\C))=\frac{2}{q-1}\max\left\{\frac{1+\sqrt{q}}{2},\frac{\sqrt{q}-1}{2}\right\}=\frac{1}{\sqrt{q}-1}.$$
    The codebook $\mathcal{B}(\C)$ is asymptotically optimal according to the Welch bound and was reported in \cite[Theorem 8]{D} based on an almost difference set.
\item[$\bullet$] Choose the irreducible cyclic code $\C$ in Lemma \ref{lem-irrecode-odd} with $m$ odd and $p\equiv 3\pmod{4}$. Combining Lemma \ref{lem-irrecode-odd} and Corollary $\ref{cor-special2}$ yields
    $$I_{\max}(\mathcal{B}(\C))=\frac{2}{q-1}\max\left\{\frac{\sqrt{1+q}}{2},\frac{\sqrt{1+q}}{2}\right\}=\frac{\sqrt{1+q}}{q-1}.$$
    The codebook $\mathcal{B}(\C)$ is optimal achieving the Welch bound and was reported in \cite{D} from a Paley difference set.
\end{enumerate}
\end{remark}

\subsection{New bounds on parameters of linear codes}
Now we apply the Welch and Levenshtein bounds to obtain new bounds on the parameters of certain special linear codes. These new bounds can be useful for judging the optimality of such codes.

\begin{theorem}\label{cor-bound}
Let $\C$ be an $[n,k,d]$ linear code over $\gf(p)$ such that
\begin{enumerate}
\item $N_1(\bc)=N_2(\bc)=\cdots=N_{p-1}(\bc)$ for all $\bc \in  \C\setminus\{\bzero\}$, and
\item $w_{\min} + w_{\max}\leq \frac{2(p-1)n}{p}$.
\end{enumerate}
Then
\begin{enumerate}
\item[i)] $d\leq \frac{p-1}{p}\left(n-\sqrt{\frac{(p^k-n)n}{p^k-1}}\right)$ provided that $p^k\geq n$.
\item[ii)] $d\leq \frac{p-1}{p}\left(n-n\sqrt{\frac{2p^k-n^2-n}{(n+1)(p^k-n)}}\right)$ provided that $p^k>n^2$.
\end{enumerate}
\end{theorem}
\begin{proof}
By the the assumptions on $\C$ and Corollary \ref{cor-special1}, we deduce that $\mathcal{B}(\C)$ defined in Equation (\ref{mycodebook-1}) is an $(p^k,n)$ codebook such that
$$I_{\max}(\mathcal{B}(\C))=\frac{(p-1)n-pw_{\min}}{n(p-1)}.$$
Then the conclusions follow from the Welch bound and Levenshtein
bound in Lemmas \ref{lem-wel} and \ref{lem-lev}.
\end{proof}

\begin{remark}
We now present an example to demonstrate that the 
bounds in Theorem \ref{cor-bound} could be tighter than the well-known Griesmer bound in Lemma \ref{GMbound}.
Let $p$ be an odd prime and $m$ is an even integer. Let $\C$ be the $\left[p^{m-1}+(p-1)p^{\frac{m}{2}-1}-1,m\right]$ linear code in \cite[Theorem 5]{ZXF} with complete weight enumerator 
    \begin{align*}
    &x_0^{p^{m-1}+(p-1)p^{\frac{m}{2}-1}-1}+\left(p^{m-1}+(p-1)p^{\frac{m}{2}-1}-1\right)x_0^{p^{m-2}+(p-1)p^{\frac{m}{2}-1}-1}\prod_{i\in\gf(p)^*} x_i^{p^{m-2}}+\\
    &(p-1)\left(p^{m-1}-p^{\frac{m}{2}-1}\right)x_0^{p^{m-2}-1}\prod_{i\in\gf(p)^*}x_i^{p^{m-2}+p^{\frac{m}{2}-1}}. 
    \end{align*}
    It is easy to verify that this code  satisfies the conditions of Theorem \ref{cor-bound} for even $m\geq 4$. Let $p=3$ and $m=4$. Then $\C$ is an $[32,4,18]$ linear code which is optimal with respect to the first bound in Theorem \ref{cor-bound}. However, the parameters of this code cannot achieve the Griesmer bound.
\end{remark}

There exist many linear codes that satisfy the conditions of Theorem \ref{cor-bound}. Interested readers are referred to the relevant literature on such linear codes.

\section{A family of linear codes from a piecewise function and asymptotically optimal codebooks}
In this section, we construct a family of linear codes using a piecewise function. Then, by applying Corollary \ref{cor-special1}, we obtain a family of asymptotically optimal codebooks derived from these linear codes.

Let $q=p^m$, where $p$ is an odd prime and $m$ is a positive integer. Let $\gf(q^2)^*=\langle \alpha \rangle$ and define a piecewise function over  $\gf(q^2)$ by
\begin{eqnarray*}
f(x)=
\left\{
\begin{array}{ll}
x^q+x & \mbox{ if } x \in \langle \alpha^2 \rangle,\\
x & \mbox { if } x \in \alpha\langle \alpha^2 \rangle,\\
0 & \mbox{ if }x=0.
\end{array}
\right.
\end{eqnarray*}
Define 
\begin{align}
D:=\{f(x):x\in\gf(q^2)^*\}\setminus\{0\}\label{defineSet-1}.
\end{align}
Assume that all the elements of $D$ are given by $d_1,d_2,\ldots, d_n$. 
Then we then obtain a linear code $\C_D$ over $\gf(p)$ as follows:
\begin{eqnarray}
\C_D:=\left\{\left(\Tr_{q^2/p}(ad_1),\Tr_{q^2/p}(ad_2),\ldots,\Tr_{q^2/p}(ad_n)\right):a\in\gf(q^2)\right\}\label{defncode}.
\end{eqnarray}

To determine the complete weight enumerator of  $\C_D$, we need the following lemmas.

For a prime power $q$, a mapping from $\gf(q)$ to $\gf(q)$ is called $q$-to-$1$ if  the number of pre-images for every element in $\gf(q)$ is either $q$ or zero. The following lemma gives  a $q$-to-$1$ mapping. 
\begin{lemma}\label{q-to-1}\cite{RCM}
 Let the notation be as above. Then $x^q+x$ is $q$-to-$1$ over $\gf(q^2)$.
\end{lemma}

\begin{lemma}\label{lem-f-1}
Let $f(x)$ be defined as above and $b\in \gf(q)^*$. If $q \equiv 1 \pmod 4$, then $f(x)=b$ has $\frac{q+1}{2}$ solutions in $\langle\alpha^2\rangle$. If $q \equiv 3 \pmod 4$, then $f(x)=b$ has $\frac{q-1}{2}$ solutions in $\langle\alpha^2\rangle$. Besides, $f(x)=0$ has $q-1$ solutions in $\langle\alpha^2\rangle$ if and only if $q\equiv 3\pmod 4$.
\end{lemma}
\begin{proof}
Let $\eta$ be the quadratic character of $\gf(q^2)$. Note that $x^q+x \in \gf(q)$ and $\eta(x^q+x)=1$ for $x^q+x\ne 0$ and odd prime power $q$. Since $b\in \gf(q)^*$, all solutions of $f(x)=x^q+x=b$ must lie in $\langle\alpha^2\rangle$ by the definition of $f(x)$. By  Lemma \ref{q-to-1}, both $x^q+x=b$ and $x^q+x=0$ have $q$ solutions in $\gf(q^2)$ for fixed $b\in \gf(q)^*$. Then the solution set of $x^q+x=b$  over $\gf(q^2)$ is given by
$$S_b:=\left\{x+\frac{b}{2}:x\in \ker(x^q+x)\right\}.$$ Then we need to calculate $|S_b\bigcap\langle\alpha^2\rangle|$. 
For $b \in \gf(q)^*$, we have 
\begin{align}\label{eqn-1}
|S_b\bigcap\langle\alpha^2\rangle|&=\frac{1}{2}\sum_{x\in S_b}(1+\eta(x))\nonumber\\
&=\frac{q}{2}+\frac{1}{2}\sum_{x\in S_0}\eta\left(\frac{b}{2}+x\right)\nonumber\\
&=\frac{q}{2}+\frac{1}{2}\sum_{x\in S_0}\eta\left(1+\frac{2}{b}x\right)\eta\left(\frac{b}{2}\right)\nonumber\\
&=\frac{q}{2}+\frac{1}{2}\sum_{x\in S_0}\eta\left(1+\frac{2}{b}x\right)\nonumber\\
&=\frac{q}{2}+\frac{1}{2}\sum_{x\in S_0}\eta\left(1+x\right),
\end{align}
where the second last equality holds due to $\eta(\frac{b}{2})=1$ and the last equality follows from $\frac{2}{b}S_0=S_0$. Take any nonzero element $u\in S_0$ satisfying $u^q+u=0$. Then $S_0=\{ux:x\in \gf(q)\}$ and
\begin{align}\label{eqn-2}
\nonumber\sum_{x\in S_0}\eta\left(1+x\right)&=\sum_{x\in \gf(q)}\eta(1+ux)\\
\nonumber&=\sum_{x\in\gf(q)}\tilde{\eta}\left(\Norm_{q^2/q}(1+ux)\right)\\
\nonumber&=\sum_{x\in\gf(q)}\tilde{\eta}(1-u^2x^2)\\
&=-\tilde{\eta}(-u^2),
\end{align}
where $\Norm_{q^2/q}$ is the norm function from $\gf(q^2)^*$ to $\gf(q)^*$ defined by $\Norm_{q^2/q}(y)=y^{1+q}$ for $y\in \gf(q^2)^*$, $\tilde{\eta}$ is the quadratic character of $\gf(q)$ and the last equality holds due to Lemma \ref{eta(x)}. Besides, since $u^q+u=0$, we have 
\begin{eqnarray*}
(u^2)^{\frac{q-1}{2}}=u^{q-1}=-1,
\end{eqnarray*}
which implies
\begin{eqnarray}\label{eqn-3}
\tilde{\eta}(u^2)=-1.
\end{eqnarray}
 Combining Equations (\ref{eqn-1}), (\ref{eqn-2}) and (\ref{eqn-3}) yields
\begin{eqnarray*}
|S_b\bigcap\langle\alpha^2\rangle|=\frac{q}{2}+\frac{1}{2}\tilde{\eta}(-1)=
\left\{
\begin{array}{ll}
\frac{q-1}{2} & \mbox{ if } q\equiv 3\pmod 4,\\
\frac{q+1}{2} & \mbox { if } q\equiv 1\pmod 4.
\end{array}
\right.
\end{eqnarray*}

For $b=0$, $x^q+x=0$ if and only if $x^{\frac{q^2-1}{2}}=(-1)^{\frac{q+1}{2}}$ for $x\in \langle\alpha^2\rangle$. This implies that $x^q+x=0$ has solutions in  $\langle\alpha^2\rangle$ if and only if $q\equiv 3\pmod 4$. Since $x^q+x$ is $q$-to-1, there are $q-1$ solutions of  $x^q+x=0$  in $\langle\alpha^2\rangle$. 
Then the desired conclusions follow. 
\end{proof}

\begin{theorem}\label{th-linear-1}
Let $q=p^m$ with $p$ an odd prime and $m$ a positive integer. Let $D$ be defined in Equation (\ref{defineSet-1}). Then $\C_D$ defined in Equation (\ref{defncode}) is a $\left[\frac{q^2+2q-3}{2},2m,\frac{(p-1)(q^2+q)}{2p}\right]$ two-weight linear code over $\gf(p)$ whose complete weight enumerator is given by
\begin{align*}
W_{\C_D}(x_0,x_1,\ldots,x_{p-1})&=x_0^{\frac{q^2+2q-3}{2}}+\frac{q^2+2q-3}{2}x_0^{\frac{q^2+pq+q-3p}{2p}}\prod_{i\in\gf(p)^*}x_i^{\frac{q^2+q}{2p}}\\
&+\frac{(q-1)^2}{2}x_0^{\frac{q^2-qp+3q-3p}{2p}}\prod_{i\in\gf(p)^*}x_i^{\frac{q^2+3q}{2p}}.
\end{align*}
\end{theorem}

\begin{proof}
We only prove the case $q\equiv 1 \pmod 4$, and the proof for $q \equiv 3 \pmod 4$ is similar. In the following, we assume $q\equiv 1 \pmod 4$.
 By Lemma \ref{lem-f-1}, we derive the length $n$ of this code is 
$\frac{q^2-1}{2}+\frac{q^2-1}{2}/\frac{q+1}{2}=\frac{q^2+2q-3}{2}$. For any codeword $\bc_{a}=(\Tr_{q^2/p}(ax))_{x\in D}$ with $a\in \gf(q^2)^*$, denote by
$$
N_i(\bc_{a})=\left|\left\{x\in D:\Tr_{q^2/p}(ax)=i\right\}\right|,
$$
where $0\leq i \leq p-1$. By the orthogonal relation of additive characters and Lemma \ref{lem-f-1},  we have
\begin{align*}
N_i(\bc_{a})&=\frac{1}{p}\sum_{x\in D}\sum_{y\in \gf(p)}\zeta_p^{y(\Tr_{q^2/p}(ax)-i)}\\
&=\frac{n}{p}+\frac{1}{p}\left(\sum_{y\in\gf(p)^*}\zeta_p^{-yi}\sum_{x\in\alpha\langle\alpha^2\rangle}\zeta_p^{y\Tr_{q^2/p}(ax)}+\frac{2}{q+1}\sum_{y\in\gf(p)^*}\zeta_p^{-yi}\sum_{x\in \langle\alpha^2\rangle}\zeta_p^{y\Tr_{q^2/p}(ax^q+ax)}\right)\\
&=\frac{n}{p}+\frac{1}{p}\left(\sum_{y\in\gf(p)^*}\zeta_p^{-yi}\sum_{x\in\alpha\langle\alpha^2\rangle}\zeta_p^{y\Tr_{q^2/p}(u^qx)}+\frac{2}{q+1}\sum_{y\in\gf(p)^*}\zeta_p^{-yi}\sum_{x\in \langle\alpha^2\rangle}\zeta_p^{y\Tr_{q^2/p}(x(u^q+u))}\right),
\end{align*}
where $a=u^q$ for some $u\in \gf(q^2)^*$. Let $\eta$ be the quadratic character of $\gf(q^2)$. 
Note that $\eta(u^q+u)=1$ when $u^q+u\ne 0$ as $u^q+u\in \gf(q)$. Besides, it is obvious that $\gf(p)^*\subseteq \langle\alpha^2\rangle$. 
According to the definition of Gauss periods and  orthogonal relation of additive characters,  we then have
\begin{eqnarray*}
\sum_{y\in\gf(p)^*}\zeta_p^{-yi}\sum_{x\in\alpha\langle\alpha^2\rangle}\zeta_p^{y\Tr_{q^2/p}(u^qx)}=
\left\{
\begin{array}{ll}
\eta_{1}^{(2,q^2)}(p-1) & \mbox{ if } \eta(u)=1 \mbox{ and } i =0,\\
-\eta_{1}^{(2,q^2)} & \mbox{ if } \eta(u)=1 \mbox{ and } i \ne0,\\
\eta_{0}^{(2,q^2)}(p-1) & \mbox { if } \eta(u)=-1 \mbox{ and } i=0,\\
-\eta_{0}^{(2,q^2)} & \mbox { if } \eta(u)=-1 \mbox { and } i\ne 0,
\end{array}
\right.
\end{eqnarray*}
and
\begin{eqnarray*}
\sum_{y\in\gf(p)^*}\zeta_p^{-yi}\sum_{x\in \langle\alpha^2\rangle}\zeta_p^{y\Tr_{q^2/p}(x(u^q+u))}=
\left\{
\begin{array}{ll}
\eta_{0}^{(2,q^2)}(p-1) & \mbox{ if } u^q+u\ne0 \mbox{ and } i =0,\\
-\eta_{0}^{(2,q^2)} & \mbox{ if } u^q+u\ne0 \mbox{ and } i \ne0,\\
\frac{q^2-1}{2}(p-1) & \mbox { if } u^q+u=0 \mbox{ and } i=0,\\
-\frac{q^2-1}{2} & \mbox { if } u^q+u=0 \mbox { and } i\ne 0.
\end{array}
\right.
\end{eqnarray*}
By Lemma \ref{lem-Gaussperiod}, we derive $\eta_{0}^{(2,q^2)}=\frac{-1-q}{2}$ for prime $p$ such that $q\equiv 1 \pmod 4$. Note that $\eta(u)=1$ and $u^q+u=0$ cannot both occur, since
$u^q+u=0$ implies $u^{\frac{q^2-1}{2}}=(-1)^\frac{q+1}{2}=-1$, which contradicts $\eta(u)=1$. Then, Based on the above discussion, we have
\begin{eqnarray*}
N_0(\bc)=
\left\{
\begin{array}{ll}
\frac{q^2-qp+3q-3p}{2p} & \mbox{ if } \eta(u)=-1 \mbox{ and } u^q+u \ne0,\\
\frac{q^2+qp+q-3p}{2p} & \mbox{ otherwise },
\end{array}
\right.
\end{eqnarray*}
and
\begin{eqnarray*}
N_i(\bc)=
\left\{
\begin{array}{ll}
\frac{q^2+3q}{2p} & \mbox{ if } \eta(u)=-1 \mbox{ and } u^q+u \ne0,\\
\frac{q^2+q}{2p} & \mbox{ otherwise },
\end{array}
\right.
\end{eqnarray*}
for each $i\ne0$. 
It is easy to compute that the number of occurrences of the case $u^q+u\ne 0$ and $\eta(u)=-1$ is $\frac{q^2-1}{2}-(q-1)=\frac{(q-1)^2}{2}$. 
The dimension follows from the fact that the zero codeword occurs only once when $a$ runs through $\gf(q^2)$.
Then the desired conclusion follows for the case $q \equiv 1 \pmod 4$.

 For the case $q \equiv 3 \pmod 4$, the code has the same complete weight enumerator and we omit the proof here. 
\end{proof}

\begin{theorem}\label{th-cd-1}
Let $q=p^m$ with $p$ an odd prime and $m$ a positive integer. Let $\C_D$  be the linear code in Theorem \ref{th-linear-1}. Then $\mathcal{B}(\C_D)$ defined in Equation (\ref{mycodebook-1}) is a $\left(q^2,\frac{q^2+2q-3}{2}\right)$ codebook with maximum cross-correlation magnitude $\frac{1}{q-1}$ and alphabet size $p$. It is asymptotically optimal with respect to the Welch bound.
\end{theorem}

\begin{proof}
By Theorem \ref{th-linear-1}, we directly have $N=q^2$ and $K=\frac{q^2+2q-3}{2}$. By Corollary \ref{cor-special1}, the maximum cross-correlation magnitude is
\begin{align*}
I_{\max}(\mathcal{B}(\C_D))&=\frac{\max\left\{(p-1)n-pw_{\min}, pw_{\max}-(p-1)n\right\}}{n(p-1)}\\
&=\max\left\{\frac{q-3}{q^2+2q-3}, \frac{q+3}{q^2+2q-3}\right\}\\
&=\frac{q+3}{q^2+2q-3}\\
&=\frac{1}{q-1}.
\end{align*}
Substituting $N$ and $K$ into the Welch bound in Lemma \ref{lem-wel} yields 
$$
I_W=\sqrt{\frac{q^2-2q+3}{(q^2-1)(q^2+2q-3)}}.
$$
Therefore, 
$$
\lim_{q \rightarrow \infty}\frac{I_{\max}}{I_W}=\lim_{q \rightarrow \infty}\frac{q+3}{q^2+2q-3}\sqrt{\frac{(q^2-1)(q^2+2q-3)}{q^2-2q+3}}=1. 
$$
Then the desired conclusion follows.
\end{proof}

\begin{remark}
Note that $q \rightarrow \infty$ if and only if $p\rightarrow \infty$ or $m\rightarrow \infty$. 
If we fix a sufficiently small $p$ and let $m\rightarrow \infty$, then $\mathcal{B}(\C)$ can simultaneously achieve both a very small alphabet size and a small maximal cross-correlation magnitude.
In Table 1, we list the parameters of several specific codebooks. 
  As can be seen, the optimal factor $I_{\max}/I_W$ approaches 1 rapidly as $m$ increases.
  Compared with the $\left(q^2,\frac{(q-1)^2}{2}\right)$ codebook in \cite{ZF1}, the  codebook constructed in Theorem \ref{th-cd-1} has a smaller maximal cross-correlation magnitude and a different codeword length. 
  \end{remark}

\begin{table}[H]
  \centering
  \caption{Several $(N,K)$ codebooks produced in Theorem \ref{th-cd-1}}
  \begin{tabular}{ccccccc}  
    \toprule
   $p$ &$m$ & $(N,K)$ & $I_{\max}$ & $I_W$ & $I_{\max}/I_W$ \\
    \midrule
   3 &1  & $(9,6)$ &  0.5000 & 0.2500  & 2.0000\\
   3 &2  & $(81,48)$ & 0.1250 & 0.0927 & 1.3484\\
   3 &3 & $(729,390)$ & 0.0385 & 0.0346  & 1.1127\\
   3 &4 & $(6561,3360)$ & 0.0125 & 0.0121  & 1.033\\
    \bottomrule
  \end{tabular}
\end{table}
\section{Concluding remarks}
In this paper, we mainly constructed complex codebooks from $p$-ary linear codes. We summarize the main contributions as follows:
\begin{enumerate}
\item[$\bullet$] In Equation (\ref{mycodebook-1}), we have given a generic construction of complex codebooks with small alphabet sizes, which extends the construction in \cite{XDM} from binary codes to general $p$-ary linear codes.
\item[$\bullet$] The relationship between the complete weight distributions of linear codes and the maximal cross-correlation magnitudes of the corresponding codebooks has been established in Theorem \ref{th-key1}. 
\item [$\bullet$] Several new families of codebooks with small maximal cross-correlation magnitudes have been constructed in Theorems \ref{codebook1}, \ref{codebook2} and \ref{th-cd-1}. 
\item [$\bullet$] Some new bounds on the parameters of certain linear codes have been established in Theorem \ref{cor-bound}. 
\end{enumerate}
Additionally, the proposed generic construction of complex codebooks can also reproduce some known ones, using a different approach.
Using the proposed generic construction, one may obtain further new codebooks from other linear codes.


\begin{thebibliography}{99}
\bibitem{BAE} S. Bae, C. Li, Q. Yue, On the complete weight enumerators of some reducible cyclic codes, Discrete Math. 338 (12) (2015) 2275-2287.

\bibitem{BM} L. D. Baumert, R. J. Mceliece, Weights of irreducible cyclic codes, Infor. Control 20 (1972) 158-175.


\bibitem{CCKS}  A. R. Calderbank, P. J. Cameron, W.M. Kantor, and J. J. Seidel, $\Bbb Z_4$-Kerdockcodes, orthogonal spreads, andextremal Euclidean line sets, Proc. London Math. Soc. 5(2) (1997) 436–480.


\bibitem{CHS} J. H. Conway, R. H. Harding, N. J. A. Sloane, Packing lines, planes, etc.: Packings in grassmannian spaces, Exp. Math. 5 (2) (1996) 139-159.

\bibitem{DL1} C. Ding, Linear codes from some 2-designs, IEEE Trans. Inform. Theory 61 (6) (2015) 3265–3275.

\bibitem{D} C. Ding, Complex codebooks from combinatorial designs, IEEE Trans. Inf. Theory 52 (9) (2006) 4229-4235.

\bibitem{DF2} C. Ding, T. Feng, A generic construction of complex codebooks meeting the Welch bound, IEEE Trans. Inf. Theory 53 (11) (2007) 4245-4250.

\bibitem{DF} C. Ding, T. Feng, Codebooks from almost difference sets, Des. codes Crypt. 53 (11) (2007) 4245-4250.

\bibitem{DY1} C. Ding, J. Yang, Hamming weights in irreducible cyclic codes, Dis. Math. 313 (2013) 434-446.

\bibitem{DY} C. Ding, J. Yin, Signal sets from functions with optimum nonlinearity, IEEE Trans. Commun. 55 (5) (2007) 936-940.

\bibitem{DL2} K. Ding, C. Ding, A class of two-weight and three-weight codes and their applications in secret sharing.IEEE Trans. Inform. Theory 61 (11) (2015) 5835–5842.



\bibitem{FMT} M. Fickus, D. G. Mixon, J. C. Tremain, Steiner equiangular tight frames, Linear Algebra Appl. 436 (5) (2012) 1014-1027.
    
\bibitem{GM} J. H. Griesmer, A Bound for Error-Correcting Codes, IBM Journal of Research and Development 4 (5) (1960) 532-542.
    
\bibitem{HDY} Z. Heng, C. Ding, Q. Yue, New constructions of asymptotically optimal codebooks with multiplicative characters, IEEE Trans. Inf. Theory 63 (10) (2017) 6179-6187.

\bibitem{HC} Z. Heng, F. Chen, Hybrid character sums and near-optimal partial Hadamard codebooks,  Journal of Algebra 634 (2023) 790-831.

\bibitem{HY} Z. Heng, Q. Yue, Optimal codebooks achieving the Levenshtein bound from generalized bent functions over $\mathbb{Z}_{4}$, Cryptogr. Commun. 9(1) (2017) 41--53.

\bibitem{HZW} Z. Heng, P. Wang and C. Li, Hybrid character sums from vectorial dual-bent functions and asymptotically optimal complex codebooks with small alphabet sizes, IEEE Transactions on Information Theory 72(4) (2026) 2528-2542.

\bibitem{HW} H. Hu, J. Wu, New constructions of codebooks nearly meeting the Welch bound,  IEEE Trans. Inf. Theory 60 (2) (2014) 1348-1355.

\bibitem{Le} V I. Levenshtein,\ Bounds for packing of metric spaces and some of their applications, Problemy Kibernet 40 (1983) 43-110.
\bibitem{LN} R. Lidl, H. Niederreiter, Finite Fields, Cambridge Univ. Press, Cambridge, 1984.


\bibitem{LYF} C. Li, Q. Yue, F. Fu, Complete weight enumerators of some cyclic codes, Des. Codes Cryptogr. 80 (2016) 295-315.

\bibitem{LYH} C. Li, Q. Yue, Y. Huang, Two families of nearly optimal codebooks, Des. Codes Crypt. 75 (1) (2015) 43-57.

\bibitem{LIW} F. Li , Q. Wang , D. Lin, Complete weight enumerators of a class of three-weight linear codes, J. Appl. Math. Comput.  55 (1) (2017) 733-747. 
\bibitem{Luo} G. Luo,  X. Cao, New Constructions of Codebooks Asymptotically Achieving the Welch Bound, 2018 IEEE International Symposium on Information Theory (ISIT), Vail, CO, USA, 2018, pp. 2346-2350.
\bibitem{Luo2} G. Luo, X. Cao, Two classes of near-optimal codebooks with respect to the Welch bound, Adv. Math. Commun. 15 (2) (2021) 279-289.


\bibitem{MM} J. L. Massey, T. Mittelholzer, Welch's bound and sequence set for code-division muitiple-access systems, in Sequences II. New York, NY, USA: Springer-verlag, 1993, pp. 63--78.

\bibitem{RCM}Coulter R., Henderson M., A note on the roots of trinomials over a finite field, Bull. Austral. Math. Soc. 69 (2004) 429-432.


\bibitem{S} D. Sarwate, Meeting the Welch bound with equality, Proc. of SETA'98, Springer-Verlag, Berlin, Heidelberg, 1999, pp. 63-79.

\bibitem{SH} T. Strohmer,  R. W. Heath Jr., Grassmannian frames with applications to coding and communication, Appl. Comput. Harmonic Anal. 14 (3) (2003) 257-275.

\bibitem{TZZ} P. Tan, Z. Zhou, D. Zhang, A construction of codebooks nearly achieving the Levenshtein bound, IEEE Signal Processing Letters 23 (10) (2016) 1306-1309.

\bibitem{TK} V. Tarokh, I. M. Kim, Existence and construction of noncoherent unitary space-time codes, IEEE Trans. Inform. Theory 48 (12) (2002) 3112-3117.

\bibitem{TKK} E. V. Tsiligianni, L. P. Kondi, A. K. Katsaggelos, Construction of incoherent unit norm tight frames with application to compressed sensing, IEEE Trans. Inf. Theory 60 (4) (2014) 2319-2330.

\bibitem{W} L. Welch, Lower bounds on the maximum cross correlation of signal, IEEE Trans. Inf. Theory 20 (1974) 397-399.

\bibitem{WF} W. Wooters, B. Fields, Optimal state-determination by mutually unbiased measurements, Ann. Phys. 191(2) (1989) 363-381.

\bibitem{XZG} P. Xia, S. Zhou, G. B. Giannakis, Achieving the Welch bound with difference sets, IEEE Trans. Inf. Theory 51 (5) (2005) 1900-1907.

\bibitem{XDM} C. Xiang, C. Ding, S. Mesnager, Optimal codebooks from binary codes meeting the Levenshtein bound, IEEE Trans. Inf. Theory 61 (12) (2015) 6526-6535.

\bibitem{Y} N. Y. Yu, A construction of codebooks associated with binary sequences, IEEE Trans. Inf. Theory 58 (8) (2012) 5522-5533.

\bibitem{ZF1} A. Zhang, K. Feng, Two classes of codebooks nearly meeting the Welch bound, IEEE Trans. Inf. Theory 58 (4) (2009) 2507-2511.
\bibitem{ZD}D. Zhang, C. Fan, D. Peng, X. Tang, Complete weight enumerators of some linear codes from quadratic forms, Cryptogr. Commun. 9 (2017) 151–163.
\bibitem{ZXF} X. Zeng, X. Meng , J. Gao , F. Fu, Complete weight enumerators of few-weight linear codes, Cryptogr. Commun. 17 (4) (2015) 1013-1050.

\bibitem{ZDL} Z. Zhou, C. Ding and N. Li, New families of codebooks achieving the Levenshtein bound, IEEE Trans. Inf. Theory 60(11) (2014) 7382-7387.

\bibitem{ZT} Z. Zhou, X. Tang, New nearly optimal codebooks from relative difference sets, Adv. Math. Commun. 5 (3) (2011) 521-527.




\end{thebibliography}
\end{document}